\documentclass[fleqn,usenatbib]{mnras}
\usepackage{newtxtext,newtxmath}
\usepackage{CJKutf8}

\usepackage[T1]{fontenc}
\defcitealias{prime1}{Primeval~I}
\defcitealias{prime2}{Primeval~II}
\defcitealias{prime3}{Primeval~III}
\defcitealias{prime4}{Primeval~IV}
\defcitealias{prime5}{Primeval~V}
\defcitealias{prime6}{Primeval~VI}
\defcitealias{prime7}{Primeval~VII}
\defcitealias{prime8}{Primeval~VIII}
\newcommand{\teff}{$T_{\rm eff}$}
\newcommand{\kms}{km s$^{-1}$}
\newcommand{\masyr}{mas yr$^{-1}$}
\newcommand{\msun}{M$_{\odot}$}

\DeclareRobustCommand{\VAN}[3]{#2}
\let\VANthebibliography\thebibliography
\def\thebibliography{\DeclareRobustCommand{\VAN}[3]{##3}\VANthebibliography}

\usepackage{graphicx}	
\usepackage{amsmath}	

\title[Two new halo transitional brown dwarfs]{Primeval very low-mass stars and brown dwarfs -- IX. Two new transitional brown dwarfs of the Galactic halo}

\author[Z. H. Zhang et al.]{Z. H. Zhang (\begin{CJK*}{UTF8}{gbsn}张曾华\end{CJK*}),$^{1,2}$\thanks{E-mail:
zz@nju.edu.cn} 
F. Navarete,$^{3}$
M. C. G\'alvez-Ortiz,$^{4}$ 
M. R. Huang (\begin{CJK*}{UTF8}{gbsn}黄缪锐\end{CJK*}),$^{1,2}$ 
H. R. A. Jones,$^{5}$
\newauthor
L. Wang (\begin{CJK*}{UTF8}{gbsn}王灵芝\end{CJK*}),$^{6,7}$
P. Cruz,$^{8}$
Z. Guo (\begin{CJK*}{UTF8}{gbsn}郭震\end{CJK*}),$^{9,7}$
J. Osses $^{9,10}$ and
A. J. Burgasser$^{11}$
\\
$^{1}$School of Astronomy and Space Science, Nanjing University, 163 Xianlin Avenue, Nanjing 210023, China \\
$^{2}$Key Laboratory of Modern Astronomy and Astrophysics, Nanjing University, Ministry of Education, Nanjing 210023, China \\
$^{3}$Laborat\'orio Nacional de Astrof\'isica (LNA/MCTI), Rua dos Estados Unidos, 154, 37504-364 Itajub\'a, MG, Brazil \\
$^{4}$Centro de Astrobiolog{\'i}a (CAB), CSIC-INTA, Camino Bajo del Castillo s/n, Villanueva de la Ca{\~n}ada, E-28692 Madrid, Spain \\
$^{5}$Centre for Astrophysics Research, University of Hertfordshire, Hatfield, Hertfordshire AL10 9AB, UK \\
$^{6}$College of Science, Hainan Tropical Ocean University, Sanya 572022, China \\	
$^{7}$Chinese Academy of Sciences South America Center for Astronomy (CASSACA), National Astronomical Observatories, CAS, Beijing 100101, China \\
$^{8}$Telespazio UK S.L. for European Space Agency (ESA), Camino bajo del Castillo, s/n, Urbanizaci{\'o}n Villafranca del Castillo, Villanueva de la Ca{\~n}ada,\\ E-28692 Madrid, Spain \\
$^{9}$Instituto de F{\'i}sica y Astronom{\'i}a, Universidad de Valpara{\'i}so, ave. Gran Breta{\~n}a, 1111, Casilla 5030, Valpara{\'i}so, Chile \\	
$^{10}$Purple Mountain Observatory, Chinese Academy of Sciences, 10 Yuanhua Road, Nanjing 210023, China \\
$^{11}$Department of Astronomy \& Astrophysics, UC San Diego, La Jolla, CA 92093, USA \\
}

\date{Accepted 2026 December 08. Received 2026 December 06; in original form 2026 November 01}

\pubyear{\the\year{}}

\begin{document}
\label{firstpage}
\pagerange{\pageref{firstpage}--\pageref{lastpage}}
\maketitle

\begin{abstract}
CWISE J011552.59$-$454814.1 (J0115$-$45) and CWISE J021059.50$-$395414.2 (J0210$-$39) are high proper motion ultracool dwarf candidates identified in 2025. Their proper motions, combined with photometric distances, implied extremely high tangential velocities suggestive of Galactic halo membership. Metal-poor L dwarfs have bluer near-infrared colours than solar-metallicity field dwarfs, so the photometric spectral types and distances of such candidates can be systematically biased, and spectroscopic confirmation is required. We obtained 950--2470 nm spectra of both objects. They show enhanced collision-induced H$_2$ absorption and a suppressed $K$-band continuum, which are characteristic of subsolar metallicity. We classify them as esdL7 and sdL8 subdwarfs, with spectrophotometric distances of $59
\pm7$ and $47\pm6$ pc and tangential velocities of $294^{+36}_{-34}$ and $159^{+22}_{-20}$ km s$^{-1}$. Their space velocities confirm J0115$-$45 as a halo member and indicate that J0210$-$39 is a probable halo member, although thick-disc membership cannot be ruled out. Comparison with the SAND model atmospheres yields $T_{\rm eff}$ = 1800 and 1700 K and [Fe/H] = $-1.5$ and $-0.85$, respectively. Evolutionary models give masses of $0.0805 \pm 0.0010$ and $0.077 \pm 0.002$ M$_{\odot}$, just below the metallicity-dependent steady hydrogen-burning minimum mass. This adds two metal-poor transitional brown dwarfs to the small sample of objects in the substellar subdwarf gap.
\end{abstract}




\section{Introduction}
The recognition that stellar populations within the Milky Way have distinct chemical and kinematic properties is a foundational development in modern astrophysics. Following the identification of the Galactic halo \citep{oort24} and the classification of discrete stellar populations \citep{baad44}, \citet{roma50} established a fundamental correlation between metallicity and kinematics: metal-poor stars have systematically higher space velocities than their metal-rich counterparts. The oldest and most metal-poor component, the halo, is therefore most efficiently traced by objects with large proper motions (PMs) and high tangential velocities.

At the bottom of the main sequence, Population II is represented by ultracool subdwarfs, metal-poor objects of spectral types late-M, L and T \citep[e.g.][]{gizis97,burg03,schn20}. L subdwarfs are of particular interest because they straddle the steady hydrogen-burning minimum mass (SHBMM), which increases towards lower metallicity \citep[][hereafter \citetalias{prime2}]{prime2}. Objects with masses just below the metallicity-dependent SHBMM undergo unsteady hydrogen fusion, cool slowly over the age of the Galaxy, and populate a `halo brown dwarf transition zone' in the \teff\ versus metallicity plane (\citetalias{prime2}; \citealt[][hereafter \citetalias{prime3}]{prime3}). Because this zone is sparsely populated, a `substellar subdwarf gap' appears in the spectral sequence of L subdwarfs (\citetalias{prime3}; \citealt[hereafter \citetalias{prime6}]{prime6}). Only a few dozen L subdwarfs \citepalias{prime4} and roughly a dozen halo transitional brown dwarfs are currently known \citepalias{prime3}, so every spectroscopically confirmed addition is valuable for testing metal-poor atmosphere and evolutionary models \citep[e.g.][]{alva24,gera24}.

All-sky mid-infrared imaging by the \textit{Wide-field Infrared Survey Explorer} \citep[\textit{WISE};][]{wrig10} and its continuing NEOWISE survey has become the primary resource for finding nearby high-PM ultracool dwarfs \citep[e.g.][]{catwise}. Recently, \citet{karp25} identified a large number of new high-PM ultracool dwarf candidates in the unTimely catalogue \citep{meis23} of epochal \textit{WISE} detections. Some of these have very high estimated tangential velocities and are therefore promising metal-poor halo candidates.

This is the ninth paper of a series titled {\sl Primeval very low-mass stars and brown dwarfs}. The series has presented a classification scheme for L subdwarfs \citep[][hereafter \citetalias{prime1}]{prime1}; the most metal-poor substellar object known \citepalias{prime2}; the population of transitional brown dwarfs \citepalias{prime3}; the properties of L subdwarfs \citep[][hereafter \citetalias{prime4}]{prime4} and T subdwarfs \citepalias{prime6}; the first halo white dwarf + L subdwarf binary system (\citealt[][hereafter \citetalias{prime5}]{prime5}; \citep[][hereafter \citetalias{prime8}]{prime8}); the first wide M + L extreme subdwarf binary \citep[][hereafter \citetalias{prime7}]{prime7}. In this paper we present near-infrared (NIR) spectroscopic follow-up of two high-PM candidates from \citet{karp25}, CWISE J011552.59$-$454814.1 and CWISE J021059.50$-$395414.2, and show that both are metal-poor transitional brown dwarfs in the halo transition zone. Section \ref{sobs} describes the target selection and observations. Section \ref{schar} presents their spectral classification, atmospheric parameters, distances, radial velocities (RVs), and space velocities. Section \ref{sdisc} discusses their masses and evolutionary status, and Section \ref{sconc} summarizes our conclusions.

\section{Target selection and observations}
\label{sobs}

\subsection{Target selection}
\label{starget}

\begin{figure}
	\includegraphics[width=0.499\columnwidth]{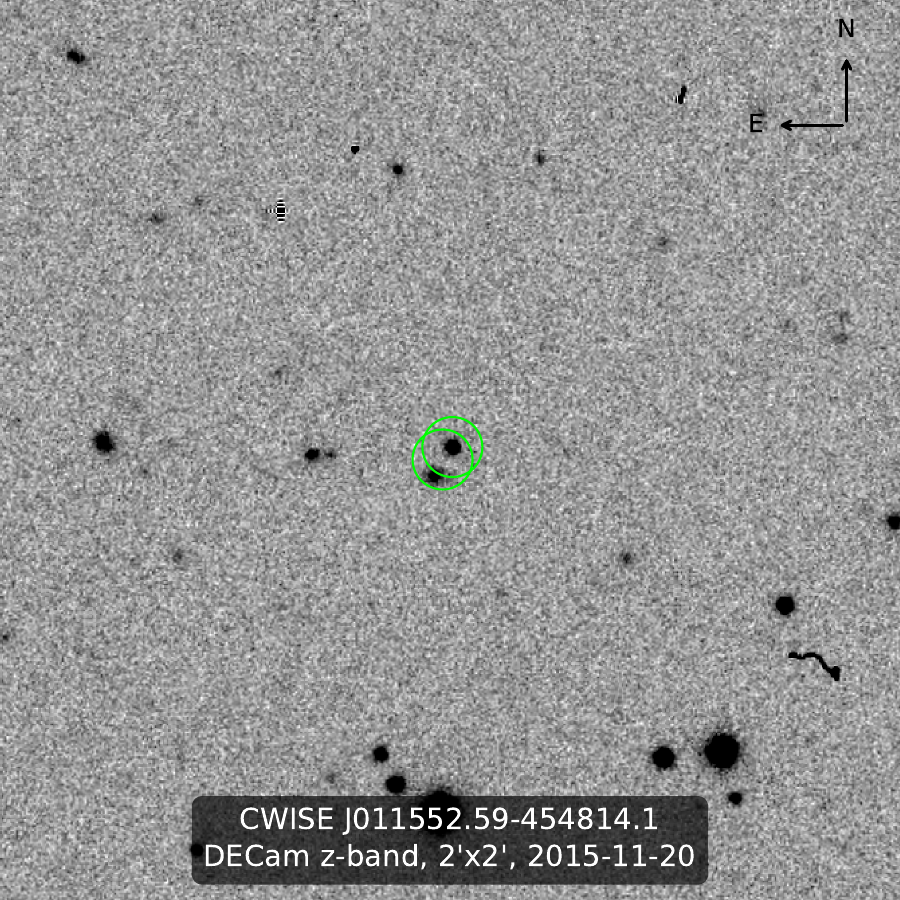} 
	\includegraphics[width=0.499\columnwidth]{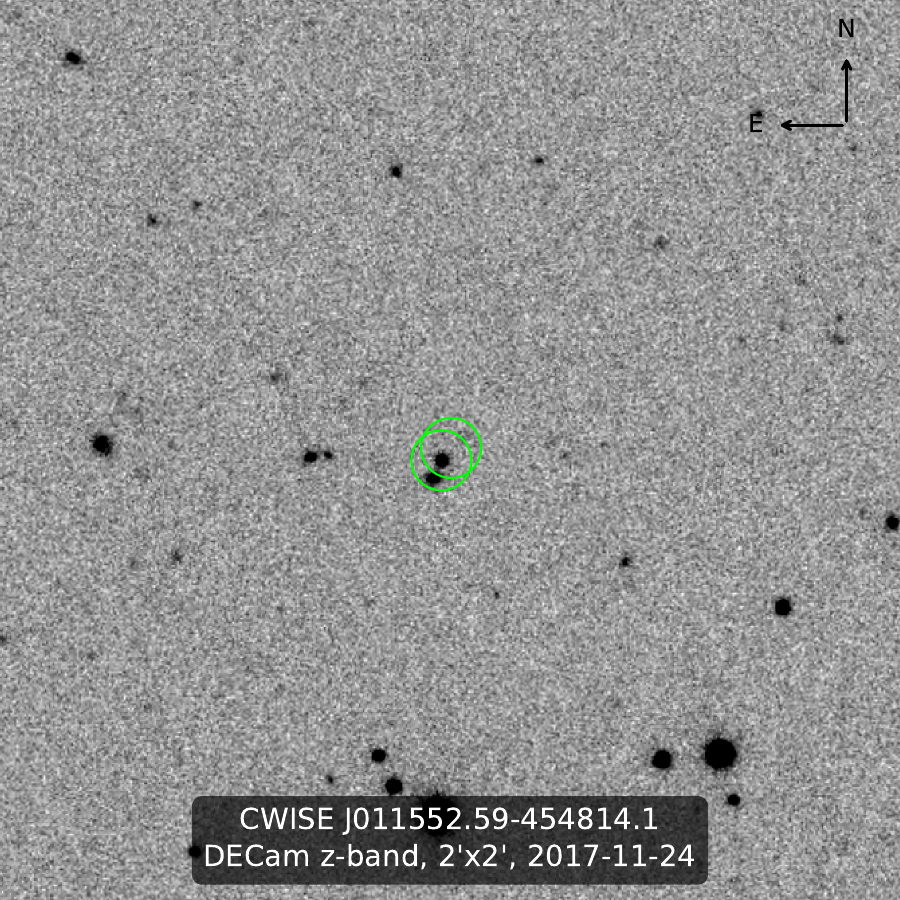} \\
	\includegraphics[width=0.499\columnwidth]{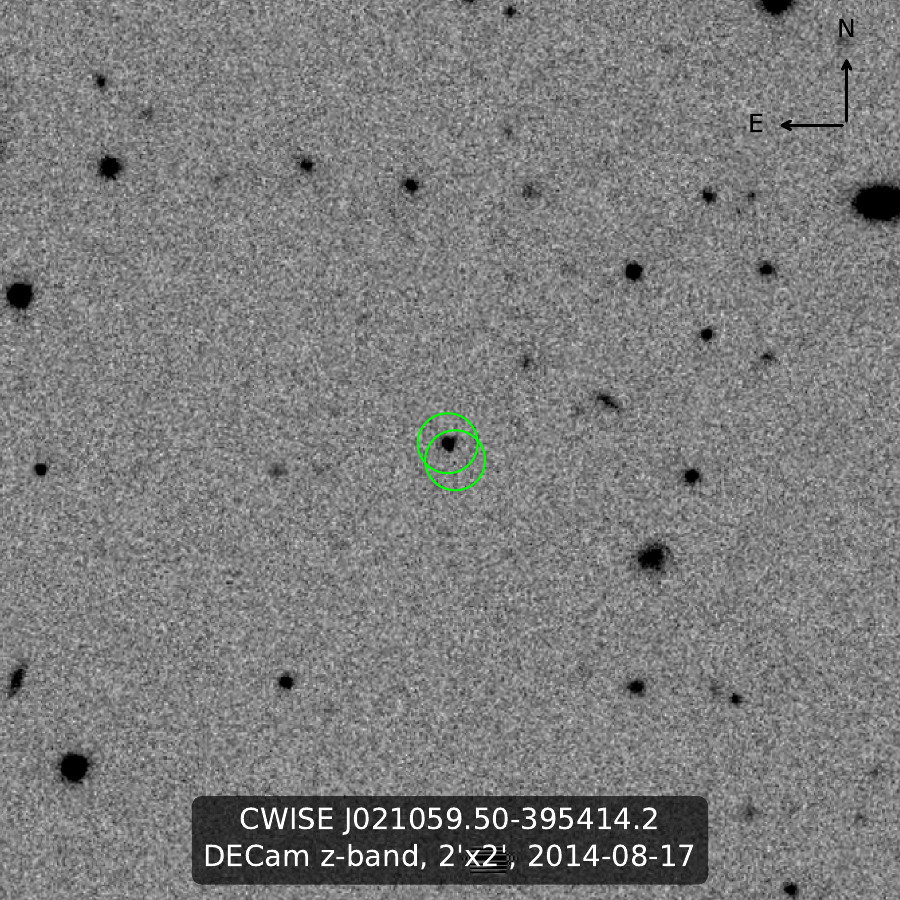} 
	\includegraphics[width=0.499\columnwidth]{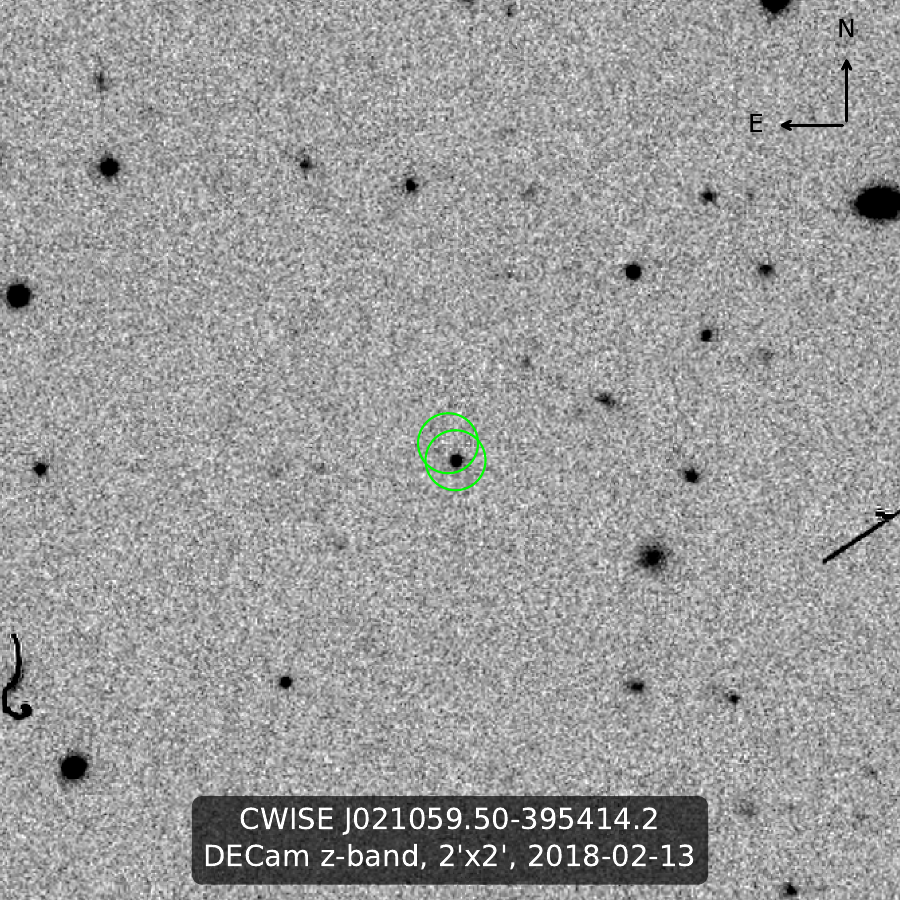} 
    \caption{
    DECam $z$-band images of J0115$-$45 (upper panels) and J0210$-$39 (lower panels) observed at two epochs. Each object at both epochs are indicated by circles of 8 arcsec in diameter. All images cover a 2 arcmin field of view, oriented with north up and east to the left. J0115$-$45 is moving towards the south-east (position angle 143\fdg08) with a PM of 1.049 arcsec yr$^{-1}$, while J0210$-$39 is moving towards the south-west (203\fdg96) with a PM of 0.712 arcsec yr$^{-1}$.}
   \label{fimage}
\end{figure}

\citet{karp25} used the unTimely catalogue \citep{meis23} of epochal detections in unWISE coadds \citep{lang14,meis18}, combined with machine-learning artefact rejection, to identify 252 previously unpublished high-PM objects ($\mu \ga 300$ \masyr) with colours consistent with ultracool dwarfs. Among these, CWISE J011552.59$-$454814.1 (J0115$-$45) and CWISE J021059.50$-$395414.2 (J0210$-$39) have very high PMs of 1049 $\pm$ 21 and 712 $\pm$ 13 \masyr, respectively, and were classified photometrically as L1.6 and L3.4 dwarfs. Fig. \ref{fimage} shows two-epoch $z$-band images of both targets observed with the Dark Energy Camera \cite[DECam;][]{Flaugher15} in the Dark Energy Survey \cite[DES;][]{desdr1,desdr2}. These optical images confirmed the high PMs of both objects. 

Their estimated tangential velocities, $V_{\rm tan}$ = 565 $\pm$ 76 and 345 $\pm$ 25 \kms, suggest a halo origin.
However, if these objects are metal-poor halo members, their colours differ from those of normal field L dwarfs, so their photometric spectral types and distances, and hence their $V_{\rm tan}$, may be systematically overestimated \citepalias{prime1}. Spectroscopy is therefore required both for spectral classification and for a more reliable distance estimate.

\subsection{SOAR/TripleSpec4.1 spectroscopy}
\label{stspec}

\begin{figure*}
	\includegraphics[width=\textwidth]{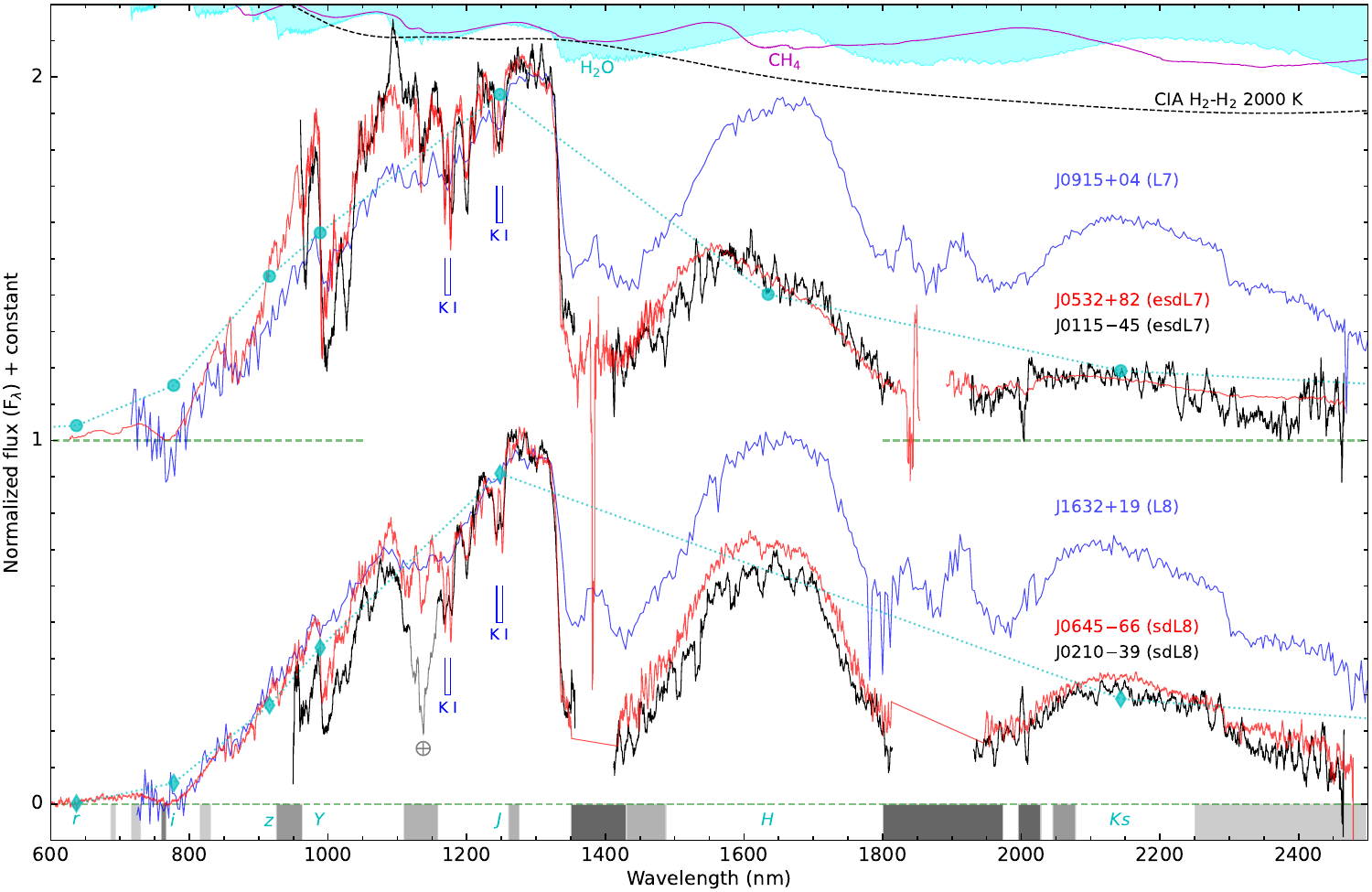}
    \caption{
NIR spectra of J0115$-$45 and J0210$-$39 observed with SOAR/TSpec (smoothed by 51 pixels) are plotted in black along with the spectra of two L subdwarfs, J0532$+$82 \citep[esdL7;][]{burg25} and J0645$-$66 \citepalias[sdL8;][]{prime4} in red. All spectra are normalized at $\sim$1300 nm. The spectra of two L dwarfs, 2MASS J09153413$+$0422045 (J0915$+$04) and 2MASSW J1632291$+$190441 \citep[J1632$+$19;][]{burg07}, are plotted in blue for comparison. The photometric SEDs of J0115$-$45 (cyan circles) and J0210$-$39 (cyan diamonds) from DES ($r, i, z, Y$) and VHS ($J, H, K_{\rm s}$) are also plotted. The H$_2$O \citep{poly18} and CH$_4$ \citep{yurc24} absorption coefficient at 1700 K from the ExoMol data base \citep{tenn20} and the CIA H$_2$--H$_2$ \citep{bory97} absorption coefficient at 2000 K are plotted on a logarithmic scale at the top. Regions of strong telluric absorption are indicated by grey bands.
    }
   \label{fspec}
\end{figure*}

We observed J0115$-$45 and J0210$-$39 with the TripleSpec4.1 NIR Imaging Spectrograph \citep[TSpec;][]{schl14} on the 4.1-m Southern Astrophysical Research (SOAR) telescope. TSpec provides simultaneous spectral coverage from 940 to 2470 nm with a resolving power of $\sim$3500 (see Fig. \ref{fspec}). J0115$-$45 and J0210$-$39 were observed through a 1.1 arcsec slit on 2025 October 5 under average seeing of 1.60 arcsec and similar airmasses (1.06 and 1.05, respectively). We adopted the default ABBA dither pattern with ten 220 s exposures for both objects.

We used the L9 dwarf DENIS-P J025503.3$-$470049 \citep{mart99} as a radial-velocity standard. We observed it with TSpec on 24 August 2023 at an airmass of 1.05, adopting the default ABBA dither pattern with eight 150 s exposures.

Data reduction employed a modified version of the IDL-based Spextool pipeline \citep{Cushing2004}, adapted to SOAR/TSpec. The process included flat-field correction, wavelength calibration using a CuHeAr arc lamp, removal of sky emission features by subtracting A and B exposures, and one-dimensional spectral extraction. Telluric correction and flux calibration were performed using observations of the standard star HIP~7941, observed right after the science targets at similar airmass values. The resulting NIR spectra exhibit a peak S/N of $\sim$15 at the center of the $YJH$ bands at the native resolution of the data.

\subsection{Magellan/FIRE spectroscopy}
\label{sfire}

We also observed both targets with the Folded-port InfraRed Echellette \citep[FIRE;][]{simc13} on the 6.5-m Magellan Baade telescope at Las Campanas Observatory on 28 January 2026. The observations used the long slit mode with a 0.6 arcsec slit, giving $R \approx 500$ over 820--2510 nm, and the standard ABBA dither pattern. J0115$-$45 was observed in six 126.8 s exposures at an airmass of 1.315--1.401, and J0210$-$39 in fourteen 126.8 s exposures at an airmass of 1.292--1.522. We reduced these spectra with \textsc{PypeIt} \citep{pypeit,pypeit:zenodo}.
Because of the short integration times, narrower slit width, and different instrument efficiency, the FIRE spectra (see online data) have a much lower SNR than the TSpec spectra, and they are therefore not used in the analysis below. 

\begin{figure*}
	\includegraphics[width=0.495\textwidth]{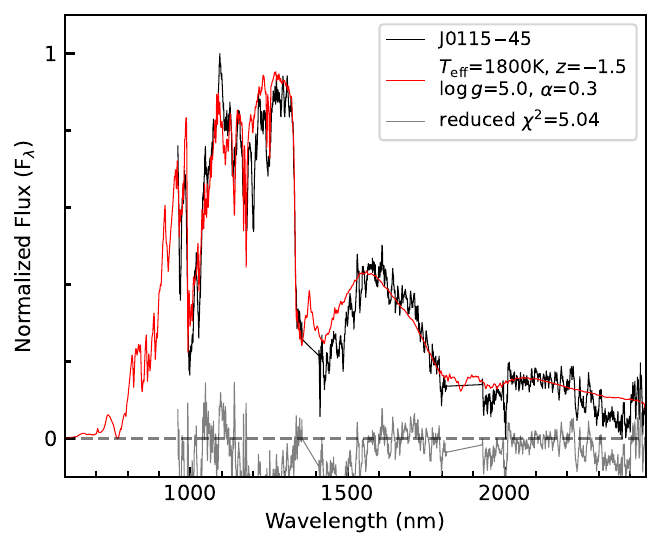} 
	\includegraphics[width=0.495\textwidth]{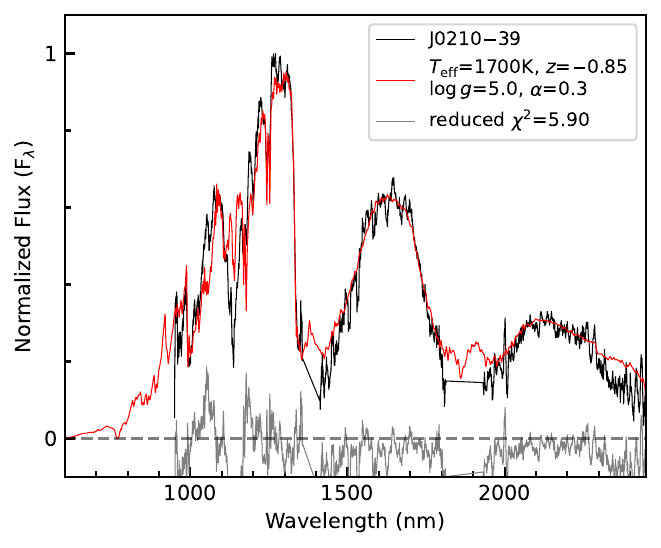} 
    \caption{SAND model fits to the TSpec spectra of J0115$-$45 and J0210$-$39 (black curves), based on minimum-$\chi^2$ fits with linearly interpolated models. Parameters of the best-fitting model (red curves) are indicated in each plot. }
   \label{fspecfit}
\end{figure*}

\begin{figure*}
	\includegraphics[width=\textwidth]{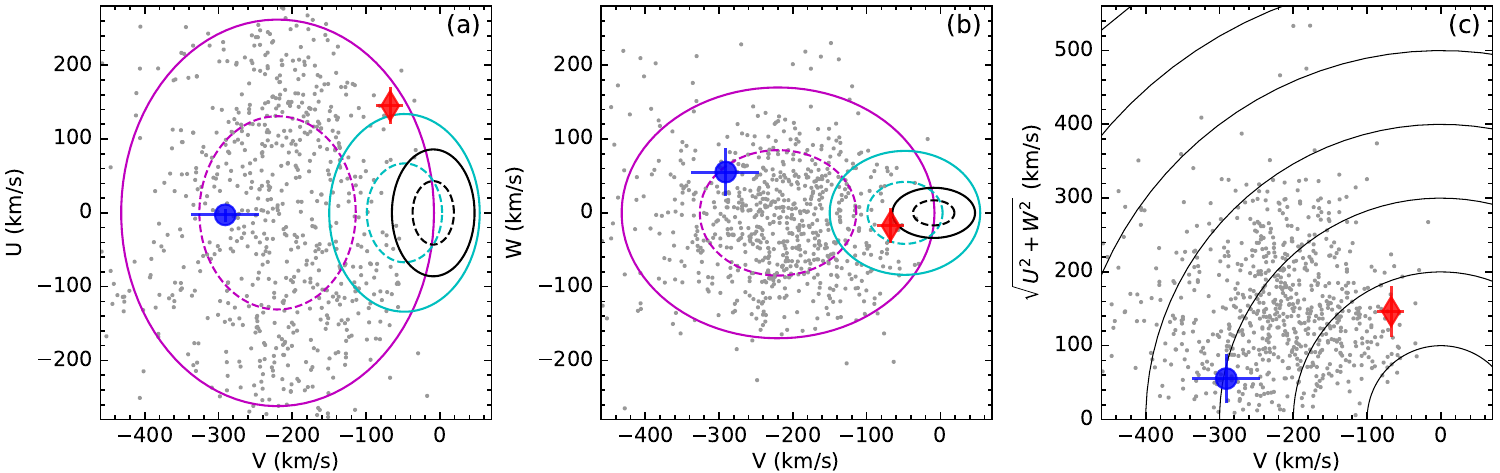}
    \caption{Galactic space velocities of J0115$-$45 (blue dot) and J0210$-$39 (red diamond) in the $U$--$V$ (left) and $W$--$V$ (right) planes, and the Toomre diagram. 
     Known esdM and usdM subdwarfs (grey dots) with full kinematics \citep{zhan13} are shown for comparison. The ellipses in panels (a, b) from right to left are 1$\sigma$ (dashed) and 2$\sigma$ (solid) velocity dispersions of the Galactic thin disc (black), thick disc (cyan) and halo (magenta), respectively \citep{redd06}. }
   \label{fuvw}
\end{figure*}

\begin{figure}
	\includegraphics[width=\columnwidth]{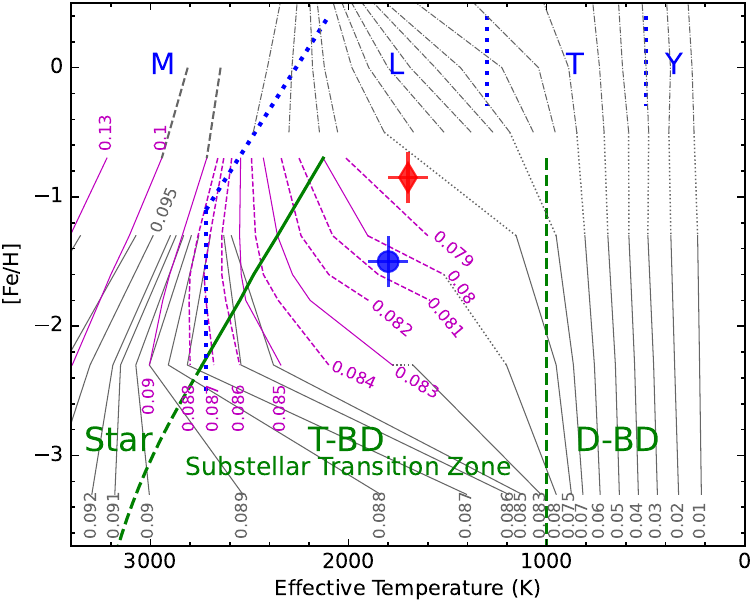}
    \caption{The substellar transition zone (between green lines) revealed in the \teff\ vesus [Fe/H] plane \citepalias{prime2} by 10 Gyr iso-mass contours (with labelled mass in M$_{\odot}$) derived from evolutionary models \citep{bara97,bara03,chab97,burr98,marl21}. J0115$-$45 and J0210$-$39 are indicated with a blue circle and a red diamond, respectively. }
   \label{ftm}
\end{figure}

\begin{table}
 \centering
  \caption[]{Properties of J0115$-$45 and  J0210$-$39. }
\label{tprop}
  \begin{tabular}{l c c }
\hline
CatWISE &  J011552.59$-$454814.1 & J021059.50$-$395414.2   \\
\hline 
Spectral type & esdL7  & sdL8   \\
$\mu_{\rm RA}$ (mas yr$^{-1}$) & $630\pm11$ [k]   & $-289\pm11$ [k] \\
$\mu_{\rm Dec}$ (mas yr$^{-1}$) & $-838\pm18$ [k]   & $-651\pm7$ [k]\\
Distance (pc) & $59.1^{+7.2}_{-6.7}$   & $47.0^{+6.4}_{-5.8}$ \\ 
$V_{\rm tan}$ (km s$^{-1}$) & $294^{+36}_{-34}$  & $159^{+22}_{-20}$  \\ 
RV (km s$^{-1}$) & 38 $\pm$ 21 & 27 $\pm$ 23  \\
$U$ (km s$^{-1}$) & $-3^{+8}_{-9}$ & $145 \pm 25$  \\
$V$ (km s$^{-1}$) & $-291^{+45}_{-47}$ & $-67^{+18}_{-19}$  \\
$W$ (km s$^{-1}$) & $55^{+33}_{-32}$ & $-18^{+24}_{-23}$  \\
$V_{\rm total}$ (km s$^{-1}$) & $296^{+56}_{-57}$ & $159^{+22}_{-20}$ \\
$g$  & 24.030 $\pm$ 0.195 [a]  & ---  \\
$r$  & 22.856 $\pm$ 0.095 [a]  & 26.947 $\pm$ 2.663 [d]   \\
$i$  & 21.009 $\pm$ 0.028 [a]  & 22.400 $\pm$ 0.077 [d]   \\
$z$  & 19.477 $\pm$ 0.014 [a]  & 20.371 $\pm$ 0.021 [d]  \\
$Y$  & 19.056 $\pm$ 0.031 [a]  & 19.707 $\pm$ 0.033 [d]   \\
$J$  & 17.054 $\pm$ 0.016 [v]  & 17.446 $\pm$ 0.017 [v]   \\
$H$   & 16.923 $\pm$ 0.028 [v]  & ---  \\
$K_{\rm s}$  & 16.701 $\pm$ 0.044 [v]  & 16.597 $\pm$ 0.043 [v]  \\
$W1$   & 16.001 $\pm$ 0.023 [w]  & 15.894 $\pm$ 0.020 [w]   \\
$W2$ & 15.582 $\pm$ 0.036 [w]   & 15.604 $\pm$ 0.040 [w]  \\
\teff~(K) & 1800   & 1700   \\
${\rm [Fe/H]}$ & $-1.5$  & $-0.85$   \\
${\rm [\alpha/Fe]}$ & 0.3  & 0.3     \\
log $g$ & 5.0 & 5.0   \\
Mass (M$_{\sun}$) & $0.0805 \pm 0.0010$ & $0.077 \pm 0.002$  \\
\hline
\end{tabular}
\begin{list}{}{}
\item[]Reference: [w] CatWISE \citep{catwise};  [a] DES DR1 \citep{desdr1}; [d] DES DR2 \citep{desdr2}; [k] \citet{karp25}; [v] VHS \citep{vhs}.
\end{list}
\end{table}

\section{Characterization}
\label{schar}
\subsection{Spectral classification}
\label{sspt}

Fig. \ref{fspec} shows the TSpec spectra of J0115$-$45 and J0210$-$39 compared with those of known L dwarfs and L subdwarfs. The spectra of both objects show typical signatures of L subdwarfs \citepalias[i.e. metal-poor L dwarfs][]{prime1}: a relatively blue NIR spectral energy distribution (SED) and a strongly suppressed $K$-band continuum caused by enhanced collision-induced absorption (CIA) of H$_2$ \citep{bory97}, which dominates the opacity at $\lambda >$ 2000 nm in high-pressure, metal-poor atmospheres. The H$_2$O absorption bands at 1200, 1400 and 1900 nm are deep in both objects, consistent with their low \teff.

The NIR spectrum of J0115$-$45 is very similar to that of the esdL7 subdwarf 2MASS J05325346$+$8246465 (J0532$+$82; \citealt{burg03,burg25}), which has a measured metallicity of [Fe/H] = $-1.6$ \citepalias{prime1}. We therefore classify J0115$-$45 as an esdL7$\pm$1 subdwarf.

The spectrum of J0210$-$39 is less extreme. Its $K$-band continuum suppression is intermediate between that of normal L dwarfs and that of J0115$-$45, and it resembles the sdL8 subdwarf ULAS J064531.20$-$660432.6 (J0645$-$66; \citealt{kirk10}; \citetalias{prime4}). Its H$_2$O bands are deeper than those of the L8 dwarf 2MASSW J1632291$+$190441 (J1632$+$19) and comparable to those of J0645$-$66, while its $K$-band continuum relative to the $J$ band is well below that of the J1632$+$19. The $H$ to $K$-band spectrum of J0210$-$39 is slightly more suppressed than that of J0645$-$66, indicating a slightly lower metallicity. We classify J0210$-$39 as an sdL8$\pm$1 subdwarf. 

For both objects, the FIRE spectra confirm the main spectral features of the strongly suppressed K-band as well as deep H$_2$O absorption bands and extending a little further into the blue to 800nm confirm the expected precipitous drop in flux. Both classifications follow the L subdwarf classification scheme of \citetalias{prime1}, in which the metallicity subclasses sdL, esdL and usdL correspond to approximately $-0.3 \ga$ [Fe/H] $> -1.0$, $-1.0 \ga$ [Fe/H] $> -1.7$ and [Fe/H] $\la -1.7$, respectively.

\subsection{Atmospheric properties}
\label{satmo}
To estimate \teff\ and metallicity we compared the TSpec spectra with the Spectral ANalog of Dwarfs (SAND) grid of model atmospheres \citep{alva24,gera24}. SAND models are computed with the \textsc{phoenix} code and span \teff\ = 700--4000 K, $\log g$ = 4.0--6.0, [Fe/H] = $-2.4$ to $+0.3$ and a range of [$\alpha$/Fe] that follows the Galactic trend, which makes them well suited to halo and thick-disc ultracool dwarfs. The models were smoothed (with a 101-pixel boxcar) to the TSpec (smoothed with a 51-pixel boxcar) resolution, resampled on to the observed wavelength grid, and compared with the observed spectra over 950--2470 nm, excluding regions affected by telluric residuals and instrumental artefacts, using a $\chi^2$ statistic with the normalization as a free parameter. 

The best-fitting models have \teff\ = 1800 K, [Fe/H] = $-1.5$ for J0115$-$45 and \teff\ = 1700 K, [Fe/H] = $-0.85$ for J0210$-$39, with $\log g$ = 5.0 in both cases, as expected for old, massive brown dwarfs. We adopt uncertainties of [$\pm$100] K in \teff\ and [$\pm$0.20] dex in [Fe/H] based on the grid spacing and the range of acceptable fits. These metallicities are consistent with the esdL and sdL subclasses assigned in Section \ref{sspt}. 
Fig. \ref{fspecfit} shows the best fitting models to J0115$-$45 and J0210$-$39.

\subsection{Distances}
\label{sdist}
Neither object has a trigonometric parallax. We therefore estimated spectrophotometric distances by comparing their VISTA Hemisphere Survey (VHS) photometry with the absolute magnitudes of L subdwarfs of the same subtype and metallicity subclass that have measured parallaxes.

The NIR spectrum of J0115$-$45 is almost identical to that of the esdL7 subdwarf J0532$+$82, which has a parallax of $40.89\pm0.28$ mas in \textit{Gaia} Data Release 4 \citep{gaia16,gaiadr4} and therefore well-determined absolute magnitudes. We assumed that J0115$-$45 and J0532$+$82 have the same $J$-, $H$- and $K\_{\rm s}$-band absolute magnitudes, adopting the MKO $J$, $H$ and $K$ magnitudes of J0532$+$82 from \citet{Faherty12}. Using the distance modulus, $m - M = 5\log\_{10} d - 5$ (with $d$ in pc), the $J$-, $H$- and $K\_{\rm s}$-band magnitudes of J0115$-$45 (Table \ref{tprop}) give distances of $60.7^{+3.4}_{-3.2}$, $61.2^{+4.0}_{-3.8}$ and $55.5^{+5.0}_{-4.6}$ pc, respectively. Their mean gives a distance of $59.1^{+7.2}_{-6.7}$ pc for J0115$-$45.

Likewise, we assumed that J0210$-$39 has the same $J$- and $K\_{\rm s}$-band absolute magnitudes as the sdL8 subdwarf J0645$-$66, which has a measured parallax of $53.8\pm2.9$ mas \citep{kirk21}. The $J$- and $K_{\rm s}$-band magnitudes of J0210$-$39 (Table \ref{tprop}) give distances of $45.0^{+3.4}_{-3.2}$ and $48.9^{+5.4}_{-4.9}$ pc, respectively. Their mean gives a distance of $47.0^{+6.4}_{-5.8}$ pc for J0210$-$39.

The uncertainty of each individual estimate includes the uncertainties of the parallax and apparent magnitudes of the reference object and of the apparent magnitude of the target, plus an additional 0.1 mag to account for possible intrinsic differences in absolute magnitude between the target and its reference object. The uncertainties of the mean distances are the individual uncertainties added in quadrature. This is a conservative choice, because the estimates from different bands are not independent. We neglected NIR extinction because both objects are nearby.

These distances are a factor of $\sim$1.9 and $\sim$2.2 smaller, respectively, than the photometric distances implied by the L1.6 and L3.4 classifications of \citet{karp25}. The corresponding tangential velocities are $V_{\rm tan} = 294^{+36}_{-34}$ and $159^{+22}_{-20}$ \kms, compared with $565\pm76$ and $345\pm25$ \kms\ in the discovery paper. Although they are substantially reduced, both values remain well above the typical $V_{\rm tan}$ of the thin-disc population. The $V_{\rm tan}$ of J0115$-$45 is characteristic of halo members, while that of J0210$-$39 is consistent with either the halo or the high-velocity tail of the thick disc (Section \ref{suvw}).

\subsection{Radial velocities}
We measured RVs from the TSpec spectra with the \textsc{fxcor} task in \textsc{iraf}\footnote{The Image Reduction and Analysis Facility (\textsc{iraf}) is distributed by the National Optical Astronomy Observatories, which are operated by the Association of Universities for Research in Astronomy, Inc., under cooperative agreement with the National Science Foundation.}, cross-correlating the observed spectra against the spectrum of the L9 dwarf, DENIS$-$P J025503.3$-$470049, which has known RV \citep[17.5 $\pm$ 2.8 km s$^{-1}$;][]{zapa07}. Because of the limited SNR, the cross-correlation was restricted to narrow windows around the strongest atomic features: the K\,{\sc i} doublets at 1169/1177 and 1244/1253 nm. Using these lines in each spectrum along with regions immediately adjacent without artefacts to measure RV. The \textsc{fxcor} velocity errors are computed from the fitted peak height and the antisymmetric noise as described by \citet{1979AJ.....84.1511T}; to these we added in quadrature the contributions from the low SNR and from the wavelength calibration precision following \citet{2001A&A...374..733B}. For J0115$-$45 we obtain RV = 38 $\pm$ 21 \kms\ from three lines, and for J0210$-$39 RV = 27 $\pm$ 23 \kms\ from the K\,{\sc i} doublet using the TSpec data. Both values are heliocentric.

\subsection{Space velocity}
\label{suvw}
With the estimated distances and measured RVs, together with the coordinates and PMs, we computed Galactic space velocities ($U, V, W$; Table \ref{tprop}) following the method of \citet{john87} and \citet{clar10}, with $U$ positive towards the Galactic Centre. J0115$-$45 and J0210$-$39 have total velocities of $V_{\rm total} = 296^{+56}_{-57}$ and $161 \pm 39$ \kms, respectively. Fig. \ref{fuvw} shows their locations in the $U$--$V$ and $W$--$V$ planes compared with the distributions of thin-disc, thick-disc and halo stars \citep{redd06,zhan13}).

J0115$-$45 has $V = -291^{+45}_{-47}$ \kms, i.e. it lags Galactic rotation by $\sim$290 \kms\ and is essentially rotating backwards. This is typical of halo stars and is incompatible with thick-disc membership.  
Combined with its extremely metal-poor NIR spectrum, which closely resembles that of the well-established halo member J0532$+$82 ([Fe/H] = $-1.6$; \citetalias{prime1}), J0115$-$45 is clearly a member of the Galactic halo.

J0210$-$39 lies in the region of the $U$--$V$ plane where the halo and thick-disc populations overlap. Its total velocity of $161 \pm 39$ \kms\ is more typical of halo stars, and its metallicity of [/H] $\approx -0.85$ is at the metal-poor end of the thick-disc distribution. However, the thick disc has a much higher local number density than the halo, so even its small high-velocity tail can contribute a non-negligible number of objects at $V_{\rm total} \sim 160$ \kms. We therefore regard J0210$-$39 as a probable halo member, although thick-disc membership cannot be excluded with the present RV uncertainty. A higher-precision RV and a trigonometric parallax would resolve this ambiguity.

\section{Discussion}
\label{sdisc}

\subsection{Masses and evolutionary status}

We estimated the masses of J0115$-$45 and J0210$-$39 by placing them in the \teff\ versus [Fe/H] plane with age-dependent iso-mass contours and the halo brown dwarf transition zone (Fig. \ref{ftm} defined in \citetalias{prime2}. For an age of 10 Gyr, appropriate for halo objects (e.g. \citep{willett26}), their \teff\ and metallicities correspond to masses of $0.0805 \pm 0.0010$ \msun\ and $0.077 \pm 0.002$ \msun, respectively. The quoted uncertainties reflect only the propagation of the \teff\ and [Fe/H] uncertainties through the iso-mass contours and do not include systematic differences between model grids.

Both masses lie below the SHBMM at the corresponding metallicities, which is $\approx$0.084 \msun\ at [Fe/H] $\approx -1.5$ and $\approx$0.08 \msun\ at [Fe/H] $\approx -0.85$ in the models used \citepalias{prime2}. J0115$-$45 and J0210$-$39 are therefore transitional brown dwarfs: objects massive enough to ignite low-rate hydrogen but not massive enough to reach a steady fusion equilibrium, so that their luminosity is only partially supported by unsteady hydrogen burning \citep[e.g. fig. 13 in][]{burr93} and they continue to cool, slowly, over the age of the Galaxy. Their \teff\ of 1700--1800 K place them within the $\sim$1000--2300 K range of the halo transition zone, where the \teff\ of a 10 Gyr old object changes very rapidly with mass and the number density of objects is correspondingly low \citepalias{prime3,prime6}.

\subsection{Context within the L subdwarf population}

The late-L subtypes esdL7 and sdL8 fall within the substellar subdwarf gap identified in \citetalias{prime3} and \citetalias{prime6}, which is particularly sparse among the esdL and usdL subclasses. J0115$-$45 is, to our knowledge, only the third late esdL subdwarf known, joining J0532$+$82 and J06164006$-$6407194  \citep{cush09}, and J0210$-$39 is one of the three known sdL8 subdwarfs together with J0645$-$66 \citep{kirk10} and ULAS J130710.22+151103.4 \citepalias{prime4}. With distances of $\sim$45--50 pc, both are also among the nearest late-L subdwarfs, and their parallaxes should be measurable with ground-based NIR astrometry or with future space missions \citep[e.g. GaiaNIR;][]{hobbs16}.

The large downward revision of the $V_{\rm tan}$ of both objects (by a factor of $\sim$2.2--2.5) illustrates a general caveat for kinematic selections of halo candidates from \textit{WISE} photometry alone. Because metal-poor L dwarfs are bluer in $J-W2$ than their solar-metallicity counterparts \citepalias[e.g. fig. 16][]{prime4}, colour-based spectral types are too early and photometric distances too large, so halo candidates with extreme $V_{\rm tan}$ should be treated as upper limits until spectroscopy is obtained. Conversely, the same bias means that genuinely metal-poor objects are preferentially flagged as extreme-velocity candidates, which makes samples such as that of \citet{karp25} efficient sources of new L subdwarfs.

\section{Conclusions}
\label{sconc}

We present SOAR/TripleSpec4.1 NIR spectroscopy of two very high PM ultracool dwarf candidates, CWISE J011552.59$-$454814.1 and CWISE J021059.50$-$395414.2, selected from the unTimely catalogue by \citet{karp25}. Our main results are as follows.
\begin{enumerate}
\item Both objects show strongly suppressed $K$-band continuum due to enhanced H$_2$ CIA and other signatures of subsolar metallicity. We spectroscopically classify J0115$-$45 as esdL7 and J0210$-$39 as sdL8, about five subtypes later than their \textit{WISE} photometric types.
\item Comparison with SAND model atmospheres yields \teff\ = 1800 and 1700 K and [Fe/H] = $-1.5$ and $-0.85$, respectively.
\item The revised spectrophotometric distances of $59.1^{+7.2}_{-6.7}$ and $47.0^{+6.4}_{-5.8}$ pc reduce the tangential velocities to $294^{+36}_{-34}$ and $159^{+22}_{-20}$ \kms. Combined with RVs of 38 $\pm$ 21 and 27 $\pm$ 23 \kms, the space velocities confirm J0115$-$45 as a halo member and indicate that J0210$-$39 is a probable halo member, although thick-disc membership cannot be ruled out.
\item Their masses of $0.0805 \pm 0.0010$ and $0.077 \pm 0.002$ \msun\ lie just below the metallicity-dependent SHBMM, making both objects halo transitional brown dwarfs. They are added to the small sample of known objects in the substellar subdwarf gap.
\end{enumerate}
Trigonometric parallaxes and higher-SNR optical to NIR spectroscopy of these two nearby late-L subdwarfs would allow a direct test of metal-poor evolutionary models at the stellar/substellar boundary.

\section*{Acknowledgements}
Based on observations obtained at the Southern Astrophysical Research (SOAR) telescope, which is a joint project of the Minist\'{e}rio da Ci\^{e}ncia, Tecnologia e Inova\c{c}\~{o}es (MCTI/LNA) do Brasil, the US National Science Foundation’s NOIRLab, the University of North Carolina at Chapel Hill (UNC), and Michigan State University (MSU). 
Based on observations collected with the Magellan Baade telescope at Las Campanas Observatory, Chile, under the programme allocated by the Chilean Telescope Allocation Committee (CNTAC), no. CN2026A-9. 
This work has made use of data from the European Space Agency (ESA) mission Gaia.
Based on observations obtained as part of the VISTA Hemisphere Survey, ESO Progam, 179.A-2010 (PI: McMahon). Data processing has been contributed by the VISTA Data Flow System at CASU, Cambridge and WFAU, Edinburgh. The VISTA Data Flow System pipeline processing and science archive are described in \citet{irwi04}, \citet{hamb08} and \citet{cros12}. 
This publication makes use of data products from the {\sl Wide-field Infrared Survey Explorer}, which is a joint project of the University of California, Los Angeles, and the Jet Propulsion Laboratory/California Institute of Technology, funded by the National Aeronautics and Space Administration. 
This project used public archival data from the Dark Energy Survey (DES). 
FN thanks for the support from CNPq (grant no. 303093/2025-0). MCGO acknowledge support from the Agencia Estatal de Investigaci{\'o}n del Ministerio de Ciencia e Innovación (AEI-MCINN) under grant no. PID2025-176415NB-I00. ZG acknowledges the supports of FONDECYT Iniciaci{\'o}n project 11260176, the China-Chile Joint Research Fund (CCJRF no.2301), and the Chinese Academy of Sciences South America Center for Astronomy (CASSACA) Key Research Project E52H540301. JO acknowledges the financial support from project GEMINI-ANID 32250005. The authors would like to thank the anonymous reviewer for his/her valuable comments.

\section*{Data Availability}
TripleSpec and FIRE spectra used are available in its online supplementary material.



\bibliographystyle{mnras}
\bibliography{2sdl} 








\bsp	
\label{lastpage}
\end{document}